\documentclass[conference]{IEEEtran}

\usepackage{graphicx}
\usepackage{amsmath}
\usepackage{amssymb}
\usepackage{xcolor}
\usepackage{balance}
\usepackage{cite}
\usepackage{booktabs}
\usepackage{makecell}
\usepackage{xspace}

\newcommand{\sysname}{OpenWiRAN\xspace}

\begin{document}

\title{\sysname: Bringing Wi-Fi Access Points under the Control of a Standard O-RAN Near-RT RIC}

\author{\IEEEauthorblockN{Roberto Riggio}

\IEEEauthorblockA{Università Politecnica delle Marche, Italy\\Email: r.riggio@univpm.it}}

\maketitle

\begin{abstract}
Open RAN has made cellular access networks programmable through open
interfaces and third-party control applications, yet Wi-Fi, the dominant
indoor access technology, is still managed by closed, vendor-specific
controllers that sit outside this ecosystem. As a result, operators of
converged venues run two disjoint control stacks, and xApps can neither
observe nor act on the Wi-Fi network. This paper presents \sysname, a
platform that exposes commodity Wi-Fi Access Points (APs) as E2 nodes of an
unmodified O-RAN Near-Real-Time RAN Intelligent Controller (Near-RT RIC).
\sysname comprises a lightweight E2 agent running on the AP, a Wi-Fi
service model that maps per-station, per-radio and per-AP measurements onto
E2SM-KPM and defines control actions for channel, transmit power, client
steering and admission, and an SDK for building Wi-Fi-aware xApps. We
evaluate \sysname on a testbed with an OpenWrt One AP and five Wi-Fi
stations. The
platform delivers telemetry with reporting periods down to 100\,ms using at
most 7.0\% of the AP CPU, and executes control actions within 30.6\,ms
(95th percentile). Two xApps built on \sysname show its practical value:
load-aware band steering raises Jain's fairness index from 0.77 to 0.97,
and interference-aware channel selection recovers 93\% of the throughput
lost to a co-channel interferer.
\end{abstract}


\section{Introduction}
\label{sec:intro}

The Open Radio Access Network (O-RAN) paradigm has turned the cellular RAN
into a programmable system. Disaggregated network functions expose
standardized interfaces, and RAN Intelligent Controllers (RICs) host
third-party applications that monitor and steer the network through
data-driven closed loops~\cite{polese2023understanding}. In particular, the
Near-Real-Time RIC (Near-RT RIC) runs xApps that operate on timescales
between 10\,ms and 1\,s. They interact with the RAN through the E2 interface
and a set of E2 Service Models (E2SMs) for measurement reporting (E2SM-KPM)
and RAN control (E2SM-RC)~\cite{polese2023understanding}. Because the
service model, rather than the RIC platform, determines what an E2 node
exposes, this architecture is in principle open to new kinds of access
nodes.

Wi-Fi, however, has remained outside this ecosystem. It is still the
primary access technology indoors, in homes, campuses and enterprises, and
it increasingly shares the same venues with private 5G deployments. Yet
Wi-Fi networks are managed by proprietary WLAN controllers with closed
interfaces. Research on software-defined wireless networking has shown that
commodity Access Points (APs) can be made programmable, for example through
light virtual APs~\cite{suresh2012odin, schulzzander2014odin}, by combining
SDN and NFV abstractions~\cite{schulzzander2015opensdwn}, or through
high-level programming abstractions exposed by a Python
SDK~\cite{riggio2015abstractions}. 5G-EmPOWER went one step further and
controlled Wi-Fi APs and LTE eNBs from a single logically centralized
controller, through an open southbound protocol that abstracts the
technology-dependent aspects of each radio access
node~\cite{coronado2019empower}. These platforms demonstrated the value of a
unified, programmable control plane for heterogeneous RANs. They predate
O-RAN, however, and each relies on its own controller, abstractions and
southbound protocol. As a consequence, an operator of a converged deployment
based on O-RAN must still run two disjoint control stacks. xApps cannot
observe or act on the Wi-Fi network, and multi-RAT analytics requires ad hoc
data pipelines. The problem is becoming more pressing as Wi-Fi itself
evolves towards coordinated operation: IEEE 802.11bn (Wi-Fi~8) introduces
Multi-AP Coordination (MAPC) to meet its ultra-high-reliability
targets~\cite{galatigiordano2024wifi8, wilhelmi2026mapc}, which calls for an
open and programmable point of coordination across APs.

Recent work has begun to connect non-3GPP access to the O-RAN RIC. For
instance, Alevizaki~\textit{et al.} combine Wi-Fi and cellular signal
measurements in a positioning xApp~\cite{alevizaki2025hybrid}. These
efforts, however, target a single use case and only bring Wi-Fi
measurements to the RIC, without supporting any control operation on the
Wi-Fi network. To the best of our knowledge, no general-purpose
platform exists that lets xApps both monitor and control commodity Wi-Fi
APs through a standard, unmodified Near-RT RIC, and whose cost and
responsiveness have been quantified experimentally.

Building such a platform raises three challenges. First, E2 service models
are designed around cellular concepts such as cells, UEs and physical
resource blocks. Wi-Fi is organized instead around Basic Service Sets,
associated stations and shared airtime under contention-based access, so its
state and its control knobs must be mapped onto E2 without breaking
compatibility with existing RIC components. Second, the E2 agent must run on
AP hardware with limited CPU and memory, next to the data path it serves.
Third, unlike in cellular networks, several Wi-Fi control actions depend on
station cooperation: a client can reject a BSS transition request, and a
channel switch is effective only once stations follow it. The latency and
success rate of a control loop are therefore not entirely under the control
of the infrastructure.

In this paper we present \sysname, a platform that integrates commodity
Wi-Fi APs with a standard O-RAN Near-RT RIC. In the spirit of 5G-EmPOWER,
\sysname offers a single control plane for heterogeneous access, but it
replaces the custom controller and southbound protocol with the O-RAN Near-RT
RIC and the E2 interface. Each AP runs a lightweight E2 agent that collects
state from the Linux wireless stack and the AP daemon, and enacts control
actions on them. A Wi-Fi service model encodes per-station, per-radio and
per-AP measurements using E2SM-KPM, so existing RIC data pipelines and
KPM-based xApps can consume them unchanged. It also defines control actions
for channel and bandwidth selection, transmit power, client steering through
IEEE 802.11v BSS Transition Management~\cite{ieee80211-2020}, and
association admission. An SDK hides the encoding details and offers xApps a
common view of Wi-Fi and cellular E2 nodes. Our main contributions are:
\begin{itemize}
  \item the design of \sysname, which brings Wi-Fi APs under the control of
        a standard Near-RT RIC without modifications to the RIC platform or
        to Wi-Fi stations;
  \item a Wi-Fi E2 service model, comprising a measurement catalogue mapped
        onto E2SM-KPM and a catalogue of control actions with explicit
        semantics for actions that require station cooperation;
  \item an implementation on OpenWrt-based APs and the O-RAN Software
        Community (OSC) Near-RT RIC, released under the permissive
        Apache~2.0 open-source license\footnote{Available online: https://openwiran.github.io/.};
  \item an experimental evaluation that quantifies telemetry fidelity,
        overhead and control-loop latency, and demonstrates two xApps for
        load-aware band steering and interference-aware channel
        selection.
\end{itemize}

The remainder of the paper is organized as follows.
Section~\ref{sec:background} reviews background and related work.
Section~\ref{sec:design} presents the design of \sysname and
Section~\ref{sec:impl} its implementation. Section~\ref{sec:eval} reports
the experimental evaluation, and Section~\ref{sec:conclusion} concludes the
paper.

\section{Background and Related Work}
\label{sec:background}

\subsection{The O-RAN Near-RT RIC and the E2 Interface}
\label{sec:bg-oran}

The Near-RT RIC is connected to the RAN nodes it controls, called E2 nodes,
through the E2 interface. E2 is split into an application protocol (E2AP),
which defines the signalling procedures~\cite{oran-e2ap}, and a set of E2
Service Models (E2SMs), which define the content of the messages exchanged
for a given RAN function~\cite{polese2023understanding}. Through the
\emph{E2 Setup} procedure, an E2 node advertises the RAN functions and
service models it supports. xApps then issue \emph{RIC Subscriptions} to
receive \emph{Indication} messages, either periodically or upon specific
events, and send \emph{RIC Control} messages to modify the behaviour of
the node. Two service models are central to this paper. E2SM-KPM reports
performance measurements: the E2 node advertises the metrics it can expose
at setup, and each subscription selects the metrics of interest and the
reporting mode~\cite{oran-e2sm-kpm, polese2023understanding}. E2SM-RC
defines the RAN control actions that an xApp can request and the parameters
that each action takes~\cite{oran-e2sm-rc}.

A key property of this design is that the RIC platform is agnostic to the
semantics of the service models: E2AP messages carry SM-specific payloads
that only the E2 node and the xApps need to understand. Open-source RIC
platforms, such as the OSC Near-RT RIC and FlexRIC~\cite{schmidt2021flexric},
and xApp frameworks such as xDevSM~\cite{feraudo2024xdevsm}, which hides SM
encoding and decoding behind simple APIs, have lowered the barrier to
building new E2 nodes and xApps. They have been used so far almost
exclusively with 3GPP base stations. \sysname exploits the same property to
bring a non-3GPP access node into the RIC without changes to the platform.

\subsection{Control Primitives of Commodity Wi-Fi APs}
\label{sec:bg-wifi}

Most commodity APs run Linux, often in the form of OpenWrt~\cite{openwrt},
and expose two families of programmatic hooks. The first is the
cfg80211/nl80211 kernel interface, which reports per-station statistics
(received signal strength, transmit and receive rates, retries, transferred
bytes and airtime) and per-channel survey data (busy, transmit and receive
time, and noise floor), and allows radio parameters such as transmit power
to be changed at run time. The second is the hostapd
daemon~\cite{hostapd}, which manages each Basic Service Set (BSS): it
handles authentication and association, and implements the IEEE 802.11
amendments for radio resource management, now part of the base
standard~\cite{ieee80211-2020}. Among them, 802.11k lets the AP request
neighbour and beacon reports from stations, 802.11v BSS Transition
Management (BTM) lets the AP suggest that a station move to another BSS,
and Channel Switch Announcements (CSA) move a BSS to a new channel without
disassociating its stations.

These primitives differ from cellular control in one important respect:
several of them are \emph{requests} to the station rather than commands. A
station may reject or ignore a BTM request, and support for 802.11k/v varies
across client devices. Any control framework for Wi-Fi must therefore
expose the outcome of an action, and not only its issuance, to the
application that requested it. We return to this point in
Section~\ref{sec:design}.

\subsection{Related Work}
\label{sec:related}

\textbf{Software-defined Wi-Fi.} Odin introduced the light virtual AP
abstraction, a per-client AP that simplifies association and mobility
management~\cite{suresh2012odin, schulzzander2014odin}, and OpenSDWN
extended it with datapath programmability and per-client virtual
middleboxes~\cite{schulzzander2015opensdwn}. EmPOWER proposed high-level
programming abstractions for software-defined WLANs, exposed through a
Python SDK~\cite{riggio2015abstractions}, and 5G-EmPOWER generalized this
approach to heterogeneous RANs, controlling Wi-Fi APs and LTE eNBs through a
technology-agnostic southbound protocol~\cite{coronado2019empower}. All
these platforms provide both monitoring and control of commodity APs, and
5G-EmPOWER also supports multi-RAT control. However, they rely on their own
controllers and southbound protocols, which are not interoperable with the
O-RAN architecture.

\textbf{Wi-Fi management ecosystems.} Wi-Fi EasyMesh specifies a
multi-AP network in which a single controller manages a set of agents,
using messages carried over IEEE 1905.1~\cite{easymesh}. The Telecom Infra
Project (TIP) OpenWiFi initiative provides an open, disaggregated Wi-Fi
stack, with an OpenWrt-based AP operating system and a cloud controller SDK
based on the uCentral protocol~\cite{tip-openwifi}. Both efforts open up
Wi-Fi management across vendors, but they define a control plane that is
specific to Wi-Fi and separate from the RAN control plane of a converged
network.

\textbf{Wi-Fi and cellular convergence.} 3GPP integrates Wi-Fi with the 5G
System at the core-network level, through the Non-3GPP Interworking Function
(N3IWF), the Trusted Non-3GPP Gateway Function (TNGF), and Access Traffic
Steering, Switching and Splitting (ATSSS)~\cite{3gpp-ts23501}. These
mechanisms decide how user traffic is distributed across accesses, but they
do not expose the radio state of the Wi-Fi network or provide a means to
reconfigure the APs.

\textbf{Non-3GPP access in O-RAN.} Few works have connected Wi-Fi to the
O-RAN RIC. Alevizaki~\textit{et al.} bring Wi-Fi signal-strength
measurements to the Near-RT RIC to support a hybrid positioning
xApp~\cite{alevizaki2025hybrid}. The integration addresses a single use case
and is limited to monitoring: no control operation on the Wi-Fi network is
supported.

\begin{table}[t]
\centering
\setlength{\tabcolsep}{3.5pt}
\caption{Comparison of \sysname with related approaches.}
\label{tab:related}
\begin{tabular}{lcccc}
\toprule
Approach & \makecell{Std.\\RIC} & \makecell{Wi-Fi\\meas.} &
\makecell{Wi-Fi\\control} & \makecell{Multi-\\RAT} \\
\midrule
Odin/OpenSDWN & -- & \checkmark & \checkmark & -- \\
EmPOWER & -- & \checkmark & \checkmark & -- \\
5G-EmPOWER & -- & \checkmark & \checkmark & \checkmark \\
EasyMesh/OpenWiFi & -- & \checkmark & \checkmark & -- \\
N3IWF/ATSSS & -- & -- & -- & \checkmark \\
Alevizaki \textit{et al.} & \checkmark & \checkmark & -- & \checkmark \\
\textbf{\sysname} & \checkmark & \checkmark & \checkmark & \checkmark \\
\bottomrule
\end{tabular}
\end{table}

Table~\ref{tab:related} summarizes the comparison. Existing platforms offer
fine-grained monitoring and control of Wi-Fi APs, and in the case of
5G-EmPOWER also multi-RAT control, but outside the O-RAN architecture.
Conversely, existing O-RAN works bring Wi-Fi measurements to the RIC for
specific use cases, without any means to act on the Wi-Fi network. \sysname combines the two: it exposes both measurement
and control of commodity Wi-Fi APs to xApps running on a standard,
unmodified Near-RT RIC, alongside 3GPP E2 nodes.

\section{\sysname Design}
\label{sec:design}

\subsection{Design Goals}
\label{sec:design-goals}

\sysname is guided by five goals. \textbf{(G1) Standard compliance:} Wi-Fi
APs must join the RIC as ordinary E2 nodes, using E2AP as specified and
requiring no changes to the RIC platform or to Wi-Fi stations.
\textbf{(G2) Near-real-time operation:} telemetry and control must support
loops in the 10\,ms to 1\,s range targeted by
xApps~\cite{polese2023understanding}. \textbf{(G3) Low footprint:} the
agent must run on commodity AP hardware without degrading the service
offered to users. \textbf{(G4) Extensibility:} new measurements and control
actions must be added on the AP and in the SDK only, without touching the
RIC. \textbf{(G5) Multi-RAT coexistence:} the same xApp must be able to
consume Wi-Fi and 3GPP E2 nodes side by side.

\begin{figure}[t]
\centering
\includegraphics[width=\columnwidth]{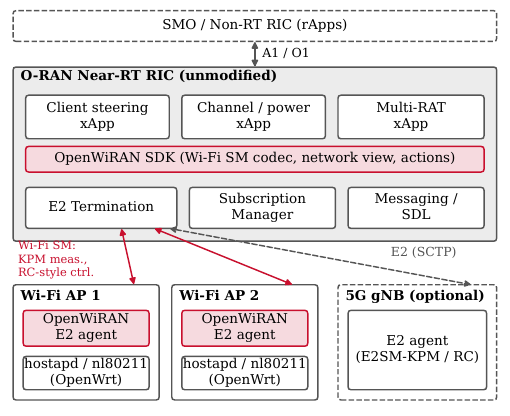}
\caption{\sysname architecture. Components introduced by \sysname are
highlighted; the Near-RT RIC platform is used unmodified.}
\label{fig:arch}
\end{figure}

\subsection{Architecture Overview}
\label{sec:design-arch}

Fig.~\ref{fig:arch} shows the architecture of \sysname. Each Wi-Fi AP runs
an \sysname E2 agent, which connects to the E2 Termination of the Near-RT RIC
over SCTP, exactly as a gNB would. The agent interacts locally with the
Linux wireless stack and with hostapd to collect measurements and enact
control actions. On the RIC side, xApps use the \sysname SDK to encode and
decode the Wi-Fi service model, while subscription management, message
routing and shared data storage are provided by the unmodified RIC platform
(G1). 3GPP E2 nodes, when present, connect to the same RIC with their
standard service models, so that a single xApp can observe and control
both access technologies (G5).

\sysname models each AP as one E2 node, identified by a global E2 node
identifier derived from the AP's base MAC address. Within a node, it
introduces a three-level hierarchy that plays the role of the cell and UE
hierarchy of cellular networks: \emph{radios}, one per physical radio
interface and frequency band; \emph{BSSs}, one per configured SSID on each
radio, identified by its BSSID; and \emph{stations}, identified by their
MAC address, which take the role of UEs. To limit the exposure of client
identifiers, the agent can optionally report stations through a
pseudonymous identifier that is stable for the duration of the association.

\subsection{AP-side E2 Agent}
\label{sec:design-agent}

The agent is composed of four modules. The \emph{collector} periodically
polls nl80211 for per-station and per-channel statistics with sampling
period $T_s$, and subscribes to hostapd events such as associations,
disassociations, BTM responses and completed channel switches. The
\emph{aggregator} turns raw samples into report values over the reporting
period $T_r$ requested by each subscription, with $T_r$ a multiple of
$T_s$. Cumulative counters $c$, such as transmitted bytes or retries, are
reported as rates,
\begin{equation}
  r(t) = \frac{c(t) - c(t - T_r)}{T_r},
  \label{eq:rate}
\end{equation}
while instantaneous quantities, such as the signal strength, are reported
as their mean over the reporting window. Aggregating on the AP rather than
streaming raw samples keeps the E2 signalling rate proportional to
$1/T_r$ and independent of $T_s$, which is key to a low footprint (G3).
The aggregator also evaluates event triggers, such as a station signal
strength falling below a threshold or the channel busy time exceeding a
threshold, and emits event-triggered reports when they fire. The \emph{E2
handler} implements E2AP: it performs E2 Setup, advertising the Wi-Fi RAN
functions together with the supported measurements and control actions,
and manages subscriptions, indications and control requests. Finally, the
\emph{actuator} translates control requests into nl80211 calls and hostapd
commands, and tracks their outcome.

\subsection{Wi-Fi Service Model}
\label{sec:design-sm}

A central design choice in \sysname is to \emph{reuse} the message
structure of the standard service models rather than defining a new one.
Measurements are encoded with E2SM-KPM~\cite{oran-e2sm-kpm}: E2SM-KPM
identifies measurements by name, and the set of names supported by a node
is advertised at E2 Setup. \sysname therefore defines a catalogue of
Wi-Fi-specific measurement names under a dedicated \texttt{WIFI.} prefix.
Per-radio and per-AP measurements are carried in node-level reports, while
per-station measurements are carried in UE-level reports, with stations in
place of UEs. As a result, generic KPM-based tools, such as data collectors
that store every indication in a time-series database, process Wi-Fi
telemetry without modification. Control actions follow the structure of
E2SM-RC~\cite{oran-e2sm-rc}: a control header selects a control style and
action, and the control message carries a list of typed parameters.
\sysname defines Wi-Fi-specific styles and actions, advertised in the RAN
function definition at E2 Setup. The trade-off of this choice is
expressiveness: some Wi-Fi state, such as the neighbour BSS list, must be
flattened into named measurements. In return, \sysname preserves
interoperability with existing RIC components (G1) and lets new
measurements and actions be added by extending the catalogue (G4).

\begin{table*}[t]
\centering
\caption{\sysname Wi-Fi service model: measurement and control catalogue.}
\label{tab:sm}
\begin{tabular}{llll}
\toprule
Scope & Item & Encoding & Source on the AP \\
\midrule
\multicolumn{4}{l}{\textit{Measurements}} \\
Station & Signal strength, Tx/Rx PHY rate and MCS & KPM, UE-level & nl80211 \\
Station & Tx/Rx throughput, retries, failed frames, airtime & KPM, UE-level, Eq.~(\ref{eq:rate}) & nl80211 \\
Radio & Channel busy/Tx/Rx time, noise floor & KPM, node-level & nl80211 survey \\
Radio & Channel and width, Tx power, no.\ of stations & KPM, node-level & nl80211, hostapd \\
BSS & Neighbour BSSs and their signal (802.11k) & KPM, node-level & hostapd \\
\multicolumn{4}{l}{\textit{Events}} \\
Station & (Dis)association, BTM response, signal below threshold & KPM, event-triggered & hostapd, aggregator \\
Radio & Busy time above threshold, channel switch completed & KPM, event-triggered & hostapd, aggregator \\
\multicolumn{4}{l}{\textit{Control actions}} \\
Radio & Set channel and width (CSA) & RC-style, radio config. & hostapd \\
Radio & Set transmit power & RC-style, radio config. & nl80211 \\
Station & BSS transition request (802.11v), disassociation & RC-style, mobility & hostapd \\
BSS & Admit/deny station association & RC-style, admission & hostapd \\
\bottomrule
\end{tabular}
\end{table*}

Table~\ref{tab:sm} lists the measurements and control actions currently
supported. On the measurement side, \sysname covers the three levels of the
hierarchy: per-station link quality and traffic, per-radio channel
occupancy and configuration, and per-BSS neighbourhood information
collected through 802.11k. On the control side, it groups actions into
three styles. \emph{Radio configuration} changes the channel and width of a
radio, using CSA so that associated stations follow the BSS, and its
transmit power. \emph{Station mobility} issues 802.11v BTM requests
towards a target BSS, possibly on another AP, or disassociates a station
as a last resort. \emph{Admission} lets an xApp decide which stations may
associate with a BSS, which complements steering by preventing a steered
station from immediately re-associating with the BSS it left.

\textbf{Two-phase control semantics.} As discussed in
Section~\ref{sec:bg-wifi}, several Wi-Fi actions depend on station
cooperation. \sysname therefore separates the \emph{execution} of an action
from its \emph{effect}. The RIC Control Acknowledge returned by the agent
confirms that the action has been executed on the AP, e.g., that the BTM
request has been transmitted or the CSA has been scheduled. The outcome of
the action at the station, such as a BTM accept or reject, the subsequent
association with the target BSS, or the completion of a channel switch, is
reported later through an event-triggered indication that carries the
identifier of the originating control request. This lets xApps measure
both latencies separately and react to failed actions, for example by
falling back from steering to admission control.

\subsection{xApp SDK and Multi-RAT Abstraction}
\label{sec:design-sdk}

The \sysname SDK is a library for xApps that hides the encoding of the Wi-Fi
service model. It maintains a \emph{network view}, i.e., a tree of APs,
radios, BSSs and stations that is updated as indications arrive, and
exposes it through a query interface and callbacks on measurements and
events. Control actions are exposed as method calls on the elements of the
view, e.g., a request to steer a station towards a target BSS. Each call
returns a handle that is resolved in two steps, following the two-phase
semantics above, so that xApp logic can wait for the effect of an action
or proceed after its execution. To support multi-RAT xApps (G5), the view
represents 3GPP cells and UEs, populated from standard E2SM-KPM indications,
alongside Wi-Fi BSSs and stations, so that an xApp can reason over both
accesses through a single interface.

\section{Implementation}
\label{sec:impl}

\textbf{E2 agent.} The \sysname E2 agent is written in Python and runs as
a service on the AP. E2AP messages, as well as the E2SM-KPM and E2SM-RC
structures used by the Wi-Fi service model, are encoded and decoded with
pycrate~\cite{pycrate}, a Python ASN.1 toolkit that ships the O-RAN E2AP
specification and is available as a package in the OpenWrt feeds. The
connection to the E2 Termination uses the kernel SCTP stack (the
\texttt{kmod-sctp} package). The collector reads per-station and
per-channel statistics from nl80211 by invoking and parsing the output of
the standard \texttt{iw} utility, and interacts with hostapd through its control interface, which it
also uses to receive events such as associations, BTM responses and
completed channel switches. The actuator maps the control actions of
Table~\ref{tab:sm} onto the corresponding hostapd commands (e.g., CSA and
BSS transition requests) and nl80211 calls (e.g., transmit power). The
agent consists of approximately 5{,}000 lines of Python code; adding a measurement
or a control action requires only a new collector or actuator entry and
the corresponding entry in the catalogue advertised at E2 Setup.

\textbf{Reference AP.} Our reference platform is the OpenWrt
One~\cite{openwrt-one}, the official development board of the OpenWrt
project, running OpenWrt~25.12. The board is based on a MediaTek MT7981B
(Filogic~820) SoC with a dual-core ARM Cortex-A53 at 1.3\,GHz and 1\,GB of
DDR4 memory, and integrates a MediaTek MT7976C dual-band Wi-Fi~6 chipset
(2$\times$2 at 2.4\,GHz and 3$\times$3 at 5\,GHz), supported by the mainline
mt76 driver.

\textbf{RIC and xApps.} On the RIC side, we use the OSC Near-RT RIC,
Release~I~\cite{osc-ric}, deployed on plain Docker rather than Kubernetes.
The \sysname SDK and the xApps used in Section~\ref{sec:eval} are written in
Python. The SDK is organized in two layers: a core layer, which implements
the Wi-Fi service model codec, the network view and the two-phase action
handles, and a thin adapter layer, which binds the core to the messaging
and subscription APIs of the OSC xApp framework.

\textbf{Portability.} \sysname is not tied to the reference setup. The
agent relies only on Python, the nl80211 interface exposed by all
cfg80211-based Wi-Fi drivers, and hostapd, all of which are standard
components of OpenWrt. It therefore runs on any OpenWrt-supported board
with at least 128\,MB of RAM; the set of available measurements depends
only on the statistics exposed by the Wi-Fi driver (e.g., per-station
airtime and channel survey data), and the agent advertises at E2 Setup only
the measurements that the underlying driver supports. Likewise, since the
agent speaks standard E2AP and encodes its payloads with the E2SM-KPM and
E2SM-RC structures, it connects to any O-RAN-compliant Near-RT RIC without
modifications. On the xApp side, only the adapter layer of the SDK is
specific to the RIC framework in use.

\section{Experimental Evaluation}
\label{sec:eval}

We evaluate \sysname along five questions. \textbf{Q1:} how faithfully
does the RIC-side view reproduce the state of the Wi-Fi network?
\textbf{Q2:} what is the cost of \sysname on the AP and on the E2
interface? \textbf{Q3:} how fast are control loops closed through the RIC?
\textbf{Q4} and \textbf{Q5:} can xApps built on \sysname improve the
Wi-Fi network in practice, for band steering and for interference
mitigation, respectively?

\subsection{Testbed and Methodology}
\label{sec:eval-setup}

\begin{table}[t]
\centering
\caption{Testbed configuration.}
\label{tab:testbed}
\begin{tabular}{lp{0.57\columnwidth}}
\toprule
Parameter & Value \\
\midrule
AP & 1$\times$ OpenWrt One (OpenWrt 25.12), 2.4 and 5\,GHz radios \\
Stations & up to 5 laptops, Ubuntu 26.10, Wi-Fi~6 \\
Channels & 2.4\,GHz: ch.~6, 20\,MHz; 5\,GHz: ch.~36, 40\,MHz \\
Near-RT RIC & OSC Release~I, plain Docker \\
RIC host & Intel NUC, Core i7-10710U, 16\,GB RAM, Ubuntu 22.04 \\
Traffic & iperf3, downlink TCP, one flow per station \\
Sampling period $T_s$ & 100\,ms ($T_s = T_r$ in Q2) \\
Reporting period $T_r$ & 100\,ms -- 10\,s \\
Repetitions & 10 runs, 95\% CI \\
\bottomrule
\end{tabular}
\end{table}

Table~\ref{tab:testbed} summarizes the testbed. It consists of a single
OpenWrt One AP, deployed in a university laboratory of about 80\,m$^2$
with typical office furniture. The AP is mounted at a height of 2\,m in a
corner of the room and operates one BSS on each of its radios: on
channel~6 with a 20\,MHz bandwidth at 2.4\,GHz, and on channel~36 with a
40\,MHz bandwidth at 5\,GHz, both outside the DFS range so that channel
switches are not delayed by channel availability checks. The AP is
connected to the RIC
host through a wired Gigabit Ethernet backhaul that carries both E2 and
user-plane traffic. The RIC host is an Intel NUC with a Core i7-10710U CPU
and 16\,GB of RAM, running Ubuntu 22.04. The testbed includes up to five
Wi-Fi stations, which are laptops running Ubuntu 26.10 with Wi-Fi~6 network
interfaces, placed between 2 and 8\,m from the AP; all of them support
802.11k and 802.11v. Unless otherwise stated, traffic is generated with
iperf3 as one downlink TCP flow per station, from a server on the wired
segment, for 60\,s per run (90\,s in Q5). This is a realistic
load for a small office or a home AP, but smaller than that of a busy
enterprise AP; Section~\ref{sec:eval-overhead} discusses how the measured
per-station costs extend to larger deployments. Although \sysname supports
multiple APs, as discussed in Section~\ref{sec:design}, all measurements
reported here use one AP; since each AP is an independent E2 node with its
own agent, the per-AP results of Q1--Q3 apply to each AP of a larger
deployment. To create controlled interference in Q5, a separate device,
outside the control of \sysname and not counted as part of the
testbed, transmits a constant 100\,Mb/s iperf3 UDP flow on channel~36.
The clocks of the RIC host, the AP and the stations are synchronized with
NTP, which is used to align the logs collected at the different
components. The latencies in Q3 are instead measured at the xApp, from
the transmission of a request to the reception of the corresponding
response, and are therefore not affected by residual clock offsets. Unless otherwise stated, each
configuration is repeated 10 times and we report mean values with
95\% confidence intervals.

\subsection{Q1: Telemetry Fidelity}
\label{sec:eval-fidelity}

We compare the time series observed by an xApp with a ground truth
collected independently of E2: per-station and per-channel counters
logged locally on the AP every 100\,ms, and the throughput reported by
iperf3 at the stations. For each measurement we compute the normalized
root mean square error (NRMSE) between the RIC-side series and the
ground truth, normalized by the range of the ground truth, while varying
the reporting period $T_r$.

\begin{figure}[t]
\centering
\includegraphics[width=\columnwidth]{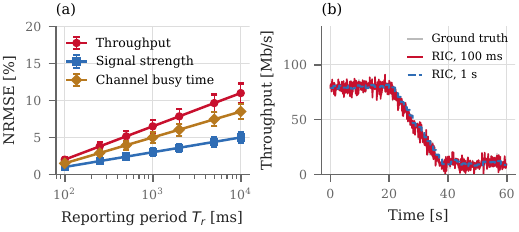}
\caption{Telemetry fidelity: (a) NRMSE of the RIC-side view vs.\ reporting
period; (b) throughput of a station moving away from its AP, as seen at
the station (ground truth) and by an xApp.}
\label{fig:fidelity}
\end{figure}

Fig.~\ref{fig:fidelity}(a) shows that the error grows with $T_r$ for all
measurements, since longer windows average out short-term dynamics, but
remains at most 6.5\% for $T_r \le 1$\,s. 
Throughput is the most sensitive metric, as it varies faster than the
signal strength or the channel busy time. 
At $T_r = 100$\,ms the residual error, between 1.0\% and 2.0\%, is due to the
misalignment between the sampling instants on the AP and the stations,
rather than to E2 transport. 
Fig.~\ref{fig:fidelity}(b) illustrates the impact of $T_r$ on event
detection: when a station walks away from the AP into the adjacent
corridor, the series observed by
an xApp subscribed with $T_r = 100$\,ms tracks the ground truth with no
measurable lag, i.e., below one sampling period, whereas with
$T_r = 1$\,s it lags the ground truth by 1\,s, one full reporting
period.
Event-triggered reports remove this trade-off for threshold events: since
the aggregator evaluates triggers at every sampling period, such events
are reported within $T_s = 100$\,ms of their occurrence, regardless of
$T_r$.

\subsection{Q2: Overhead}
\label{sec:eval-overhead}

We measure the CPU load and the memory footprint of the agent on the AP,
from \texttt{/proc} over 60\,s windows, and the E2 traffic, captured on
the SCTP association at the RIC host, while varying $T_r$ and the number of
associated stations from one to five. In these experiments the sampling
period is set equal to the reporting period, $T_s = T_r$, so that the
collector runs only as often as the subscription requires. Each station is subscribed for all the per-station
measurements of Table~\ref{tab:sm}, which is the worst case.

\begin{figure}[t]
\centering
\includegraphics[width=\columnwidth]{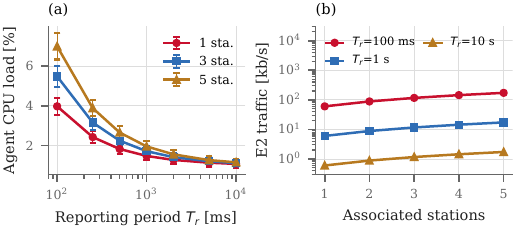}
\caption{Overhead: (a) CPU load of the E2 agent on the AP vs.\ reporting
period; (b) E2 traffic vs.\ number of associated stations.}
\label{fig:overhead}
\end{figure}

As shown in Fig.~\ref{fig:overhead}(a), the CPU load of the agent is
dominated by the collector, which invokes \texttt{iw} once per sampling
period and per radio, and therefore grows as $T_r$ (and $T_s$) shrinks and
as the number of stations increases. 
In the most demanding configuration, $T_r = 100$\,ms with five
stations, the agent uses 7.0\% of the AP CPU; for $T_r \ge 1$\,s it
stays below 2\%. 
Replacing the \texttt{iw} invocations with direct netlink access would
further reduce this cost, at the price of tighter coupling with the kernel
interface. The resident memory of the agent is 38.4\,MB with one station
and grows by about 0.4\,MB per associated station, never exceeding
40.2\,MB, well within the 128\,MB of RAM that we set as the minimum for
supported boards. 
The impact on user throughput is limited: the aggregate iperf3
throughput with the agent running at $T_r = 100$\,ms is within
5\% of the throughput without the agent.
Fig.~\ref{fig:overhead}(b) shows that, thanks to on-AP aggregation, the E2
traffic grows linearly with the number of stations and inversely with
$T_r$, reaching 172\,kb/s per AP in the worst case, a negligible load
for the backhaul. 
Since both the CPU load and the E2 traffic grow linearly with the number
of stations over the range we could test, a linear fit gives a per-station
cost of 0.76 percentage points of CPU and 28\,kb/s of E2 traffic
at $T_r = 100$\,ms. Extrapolating these values, an AP serving
30 stations would require about 26\% of the CPU and 872\,kb/s of E2
traffic at $T_r = 100$\,ms, and less than 5\% of the CPU at
$T_r = 1$\,s. 
We leave a validation of this estimate with larger station populations to
future work.

\subsection{Q3: Control-Loop Latency}
\label{sec:eval-latency}

For each control action of Table~\ref{tab:sm}, a test xApp issues
200 requests and we record the \emph{execution latency}, from the
transmission of the RIC Control Request at the xApp to the reception of the
RIC Control Acknowledge, and, for actions that require station
cooperation, the \emph{effect latency}, from the transmission of the
request to the reception of the corresponding outcome indication, e.g., the
association of the station with the target BSS after a BTM request.

\begin{figure}[t]
\centering
\includegraphics[width=\columnwidth]{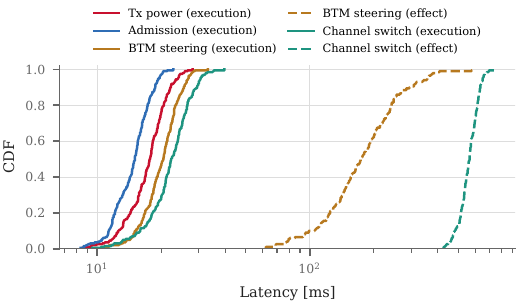}
\caption{CDF of the control-loop latency per action. Solid lines: execution
(RIC Control Acknowledge); dashed lines: effect at the station (outcome
indication).}
\label{fig:latency}
\end{figure}

Fig.~\ref{fig:latency} shows that the 95th percentile of the execution
latency is at most 30.6\,ms for every action, with medians ranging from
15.0\,ms for admission control to 22.3\,ms for channel switches,
comfortably within the near-real-time range. 
The effect latency is instead dominated by the stations. For BTM steering,
the median is 174\,ms and the 99th percentile reaches 409\,ms, reflecting
the time taken by each client to scan, decide and re-associate; all 200
requests were eventually accepted by the stations in this
experiment. 
For channel switches, the effect latency is determined by the number of
beacon intervals announced in the CSA: with 5 beacon intervals of
102.4\,ms in our configuration, the median effect latency is 565\,ms. 
These results confirm the importance of the two-phase semantics of
Section~\ref{sec:design-sm}: an xApp that only waited for the Control
Acknowledge would underestimate the median duration of a steering action
by a factor of 8.5 (174\,ms vs.\ 20.4\,ms). 

\subsection{Q4: Load-Aware Band Steering}
\label{sec:eval-uc1}

\textbf{Scenario and xApp.} The AP advertises the same SSID on its
2.4 and 5\,GHz BSSs, and five stations initially associate according to
the default client-driven policy, which concentrates four of them
on the 2.4\,GHz BSS. The steering xApp subscribes to the channel
busy time of both radios and to the per-station signal strength, including
the signal towards the other band reported in 802.11k beacon reports, with
$T_r = 1$\,s. When the difference in busy time between the two
radios exceeds a threshold $\delta = 20$ percentage points, it selects the station of the more
loaded radio whose signal towards the other band exceeds a minimum level,
and issues a BTM request towards the BSS of the other band. If the station
rejects the request, the xApp temporarily denies its association with the
source BSS through the admission action. A hold-down time prevents the same
station from being steered again within 30\,s. We compare this xApp
with the default client-driven association and with a common RSSI-threshold
heuristic, which steers to 5\,GHz every station whose signal exceeds
$-65$\,dBm, regardless of load. As metrics, we use the per-station throughput
and Jain's fairness index,
\begin{equation}
  J = \frac{\left(\sum_{i=1}^{n} x_i\right)^2}{n \sum_{i=1}^{n} x_i^2},
  \label{eq:jain}
\end{equation}
where $x_i$ is the throughput of station $i$ and $n = 5$ the number of
stations.

\begin{figure*}[t]
\centering
\includegraphics[width=\textwidth]{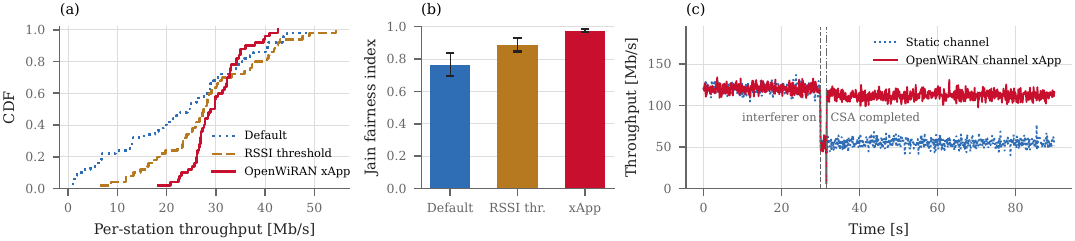}
\caption{xApps built on \sysname. Band steering (Q4): (a) CDF of the
per-station throughput over all runs (five stations per run) and (b) Jain's fairness index. Interference
mitigation (Q5): (c) throughput of a BSS before and after a co-channel
interferer is switched on.}
\label{fig:usecases}
\end{figure*}

\textbf{Results.} Fig.~\ref{fig:usecases}(a) shows that the steering xApp
raises the throughput of the worst-served stations: averaged over the
runs, the throughput of the worst-served station increases from 6.9\,Mb/s
with the default policy and 15.3\,Mb/s with the RSSI-threshold heuristic
to 24.5\,Mb/s. 
Accordingly, Jain's index in Fig.~\ref{fig:usecases}(b) grows from
0.77 with the default policy and 0.89 with the RSSI-threshold
heuristic to
0.97 with the xApp, while the aggregate throughput increases by 31\%
over the default policy (from 114.4 to 149.5\,Mb/s) and by 6\% over the
heuristic. 
Unlike the heuristic, which moves every strong station to 5\,GHz and can
simply shift the congestion to the other band, the xApp balances the
airtime of the two radios. 
The xApp issued 2.3 BTM requests per run on average, all of which were
accepted by the stations, consistently with Q3; hence, the admission
fallback was never triggered. 

\subsection{Q5: Interference-Aware Channel Selection}
\label{sec:eval-uc2}

\textbf{Scenario and xApp.} The 5\,GHz BSS serves three of the five
stations with saturated downlink TCP traffic when, at $t = 30$\,s, the
external interferer starts transmitting on channel~36. The xApp subscribes to the per-radio
channel busy, transmit and receive time with $T_r = 500$\,ms, and computes
the busy time attributable to other transmitters, i.e., the busy time
minus the transmit and receive time of the radio. When this quantity
exceeds 30\% of the airtime for $k = 2$ consecutive reports, the xApp
selects the non-DFS candidate channel with the lowest load, estimated from
the neighbour BSSs and signal levels collected through 802.11k beacon
reports, and switches the radio to it via CSA; in our experiments, it
selects channel~44. The baseline is a static channel assignment.

\textbf{Results.} Fig.~\ref{fig:usecases}(c) shows that, with a static
assignment, the throughput of the BSS drops by 54\% once the interferer
starts and never recovers. 
With the xApp, the interference is detected 1.0\,s after its onset, i.e.,
after $k = 2$ reports, the channel switch completes 0.6\,s later, in line
with the CSA effect latency measured in Q3, and the throughput recovers to
93\% of its initial value (112.1 vs.\ 120.2\,Mb/s), with a service
interruption of about 100\,ms during the switch. 
The recovery time is thus dominated by the detection window and by the
CSA countdown, which can be tuned through $T_r$, $k$ and the number of
announced beacon intervals. 

\subsection{Lessons Learned}
\label{sec:eval-lessons}

Three practical lessons emerged from our experiments. First, the
granularity of Wi-Fi telemetry is bounded by the driver rather than by
E2: some counters are updated only periodically by the firmware, which
limits the useful $T_s$. Second, client behaviour is heterogeneous:
support for and compliance with 802.11k/v vary across devices, so xApps
must treat steering as a best-effort request and plan for fallbacks,
which the two-phase semantics make explicit. Third, mapping Wi-Fi onto
cellular-centric service models is feasible but not free: identifiers
such as BSSIDs and station MAC addresses must be carried in fields
designed for cells and UEs, which calls for a standardized Wi-Fi
extension of E2SM-KPM and E2SM-RC.

\section{Conclusion}
\label{sec:conclusion}

This paper presented \sysname, a platform that brings commodity Wi-Fi APs
under the control of a standard O-RAN Near-RT RIC. \sysname exposes each AP
as an ordinary E2 node through a lightweight agent running on OpenWrt, and
defines a Wi-Fi service model that reuses the message structures of
E2SM-KPM and E2SM-RC. This makes Wi-Fi telemetry and control available to
xApps without any modification to the RIC platform or to the stations. Its
two-phase control semantics separate the execution of an action on the AP
from its effect at the station, and so handle Wi-Fi actions that depend on
station cooperation.

Our evaluation on an OpenWrt One AP shows that \sysname is lightweight and
responsive. It delivers telemetry with an error of at most 6.5\% for
reporting periods up to 1\,s, uses at most 7.0\% of the AP CPU and
40.2\,MB of memory, and executes control actions with a 95th percentile
latency of at most 30.6\,ms. Two xApps built on \sysname demonstrate its
practical value. Load-aware band steering raises Jain's fairness index
from 0.77 to 0.97, and interference-aware channel selection restores 93\%
of the throughput lost to a co-channel interferer.

Future work will follow three directions. First, we will evaluate
\sysname at a larger scale, with multiple APs and denser station
populations, and replace the \texttt{iw}-based collector with direct
netlink access to further reduce its footprint. Second, we will extend
the service model to Wi-Fi~7 and 802.11bn features, such as multi-link
operation and multi-AP coordination. Third, we will develop multi-RAT
xApps that jointly steer users across Wi-Fi and 5G E2 nodes connected to
the same RIC, and contribute the Wi-Fi service model towards
standardization.

\balance
\bibliographystyle{IEEEtran}
\bibliography{openwiran}

\end{document}